\documentclass[conference,9pt,letterpaper]{IEEEtran}
\IEEEoverridecommandlockouts

\usepackage[T1]{fontenc}
\usepackage{cite}
\usepackage{amsmath,amssymb,amsfonts}
\usepackage{graphicx}
\usepackage{booktabs}
\usepackage{xcolor}
\usepackage{xspace}
\usepackage{url}
\usepackage[colorlinks=true,linkcolor=refred,citecolor=refblue,urlcolor=refblue]{hyperref}
\definecolor{refblue}{RGB}{0,70,160}
\definecolor{refred}{RGB}{165,30,30}
\usepackage{pifont}

\newif\ifincludedisclosure
\includedisclosuretrue

\newcommand{\methodname}{SailDSE}
\newcommand{\sys}{\methodname\xspace}
\newcommand{\papertitle}{SailDSE: Selective and Adaptive Intervention with LLMs for Hardware Design Space Exploration}

\makeatletter
\newcommand{\resdef}[2]{\expandafter\gdef\csname res@#1\endcsname{#2}}
\newcommand{\res}[1]{\csname res@#1\endcsname}
\makeatother
\resdef{forks/n_rows}{300}
\resdef{forks/n_rows_a2}{270}
\resdef{forks/n_kernels}{10}
\resdef{forks/n_seeds}{3}
\resdef{forks/n_runs}{30}
\resdef{forks/r1/n}{30}
\resdef{forks/r1/mean}{0.277}
\resdef{forks/r1/median}{0.000}
\resdef{forks/r1/pos_pct}{43}
\resdef{forks/stall/n}{117}
\resdef{forks/stall/mean}{0.015}
\resdef{forks/stall/pos_pct}{18}
\resdef{forks/nostall/n}{123}
\resdef{forks/nostall/mean}{-0.016}
\resdef{forks/nostall/pos_pct}{22}
\resdef{forks/out/n}{270}
\resdef{forks/out/ahead/pct}{23}
\resdef{forks/out/improved/pct}{48}
\resdef{forks/cost/tokens_k}{36}

\resdef{eval/setup/evals}{48}
\resdef{eval/setup/init}{8}
\resdef{eval/setup/search}{40}
\resdef{eval/setup/seeds/word}{six}
\resdef{eval/setup/pool_tasks}{63}
\resdef{eval/setup/n_tasks}{135}
\resdef{eval/tl/alexnet/mix/p}{0.008}
\resdef{eval/tl/n_workloads/word}{three}
\resdef{eval/maestro/rf/abs}{0.140}
\resdef{eval/maestro/mix/abs}{0.097}
\resdef{eval/maestro/mix/ci}{[+0.035, +0.158]}
\resdef{eval/maestro/mix/p}{0.027}
\resdef{eval/maestro/noadvice/abs}{0.038}
\resdef{eval/maestro/noadvice/p}{0.19}
\resdef{eval/pool/rf/abs}{0.037}
\resdef{eval/pool/rf/ci}{[+0.020, +0.055]}
\resdef{eval/pool/rf/p}{$9\times10^{-5}$}
\resdef{eval/pool/mix/abs}{0.010}
\resdef{eval/pool/mix/ci}{[$-$0.005, +0.028]}
\resdef{eval/pool/mix/p}{0.39}
\resdef{eval/pool/rf_unseen/abs}{0.039}
\resdef{eval/e4/sys/gain}{0.154}
\resdef{eval/e4/sys/p}{0.008}
\resdef{eval/analog/mix/abs}{0.031}
\resdef{eval/analog/mix/p}{0.049}
\resdef{eval/rename/vs_ours/d}{+0.003}
\resdef{eval/rename/vs_ours/ci}{[$-$0.016, +0.023]}
\resdef{eval/rename/tasks}{44}
\resdef{eval/rename/seeds/word}{three}
\resdef{eval/tasktext/timeloop/min_vs_full/abs}{0.090}
\resdef{eval/tasktext/timeloop/min_vs_full/p}{0.008}
\resdef{eval/tasktext/timeloop/min_vs_base/abs}{0.115}
\resdef{eval/tasktext/timeloop/min_vs_base/p}{0.039}
\resdef{eval/agentdse/usd}{0.049}
\resdef{eval/agentdse/all/ours_m/d}{+0.008}
\resdef{eval/agentdse/all/ours_m/ci}{[$-$0.007, +0.023]}
\resdef{eval/agentdse/all/ours_m/cost_saving_pct}{43}
\resdef{eval/agentdse/all/n_benchmarks/word}{eleven}
\resdef{eval/agentdse/set/analog/abs}{0.048}
\resdef{eval/agentdse/set/analog/p}{0.014}
\resdef{eval/tl/alexnet/agentdse_lead/abs}{0.075}
\resdef{eval/tl/alexnet/agentdse_lead/p}{0.20}
\resdef{eval/tl/alexnet/agentdse_final}{0.917}
\resdef{eval/tl/alexnet/ours_m_final}{0.742}
\resdef{eval/agentdse/calls}{26.1}
\resdef{eval/ours_m/usd}{0.028}
\resdef{eval/ours_m/calls}{12.2}
\resdef{eval/base/fw/n/word}{twelve}
\resdef{eval/base/fw/tasks}{26}
\resdef{eval/base/fw/seeds/word}{three}
\resdef{eval/base/fw/n_non_bo/word}{ten}
\resdef{eval/base/fw/gain_p_max}{$2\times10^{-4}$}
\resdef{eval/abl/noagent/deepseek/abs}{0.017}
\resdef{eval/abl/noagent/deepseek/p}{0.004}
\resdef{eval/abl/noagent/haiku/abs}{0.028}
\resdef{eval/abl/noagent/haiku/p}{$2\times10^{-5}$}
\resdef{eval/abl/noguid/haiku/p}{0.43}
\resdef{eval/e9/noguid/d}{$-$0.009}
\resdef{eval/e9/noguid/ci}{[$-$0.026, +0.009]}
\resdef{eval/e9/valid/full_pct}{72}
\resdef{eval/e9/valid/noguid_pct}{62}
\resdef{eval/e9/valid/p}{0.008}
\resdef{eval/policy/haiku/always_agent/d}{0.000}
\resdef{eval/policy/haiku/always_agent/ci}{[$-$0.008, +0.008]}
\resdef{eval/policy/haiku/always_agent/cost}{2.2}
\resdef{eval/timing/two/d}{0.000}
\resdef{eval/timing/random/d}{+0.001}
\resdef{eval/llm/opus/pairs}{72}
\resdef{eval/llm/n_settings/word}{seven}
\resdef{eval/llm/q_lo}{0.770}
\resdef{eval/llm/q_hi}{0.813}
\resdef{eval/llm/tasks}{24}
\resdef{eval/llm/cost_range}{27}
\resdef{eval/cost/alexnet/equal_time_wins}{15}
\resdef{eval/cost/alexnet/equal_time_losses}{8}
\resdef{eval/cost/alexnet/model_evals}{45}
\resdef{eval/cost/resnet50/equal_time_wins}{29}
\resdef{eval/cost/resnet50/equal_time_losses}{5}
\resdef{eval/cost/resnet50/model_evals}{8.3}
\resdef{eval/cost/mobilenetv2/equal_time_wins}{30}
\resdef{eval/cost/mobilenetv2/equal_time_losses}{5}
\resdef{eval/cost/mobilenetv2/model_evals}{5.2}
\resdef{eval/cost/model_s_lo}{125}
\resdef{eval/cost/model_s_hi}{144}
\resdef{eval/cost/runs_per_workload}{48}
\resdef{eval/sys/tl/gain_lo}{0.177}
\resdef{eval/sys/tl/gain_hi}{0.212}
\resdef{eval/sys/tl/rel_lo}{51}
\resdef{eval/sys/tl/rel_hi}{76}
\resdef{eval/sys/tl/match_min}{69}
\resdef{eval/table/n_search_analog}{11}
\resdef{eval/table/tl3/any/p}{$1\times10^{-7}$}
\resdef{eval/table/nl_ahead_names}{TpuGraphs}
\resdef{eval/table/bo_above_nl_pools/word}{seven}
\resdef{eval/table/analog/fin_agent}{0.665}
\resdef{eval/table/analog/fin_ours}{0.593}
\resdef{eval/table/fin_bo_ge/word}{six}
\resdef{eval/table/n_search}{15}

\resdef{rev/units/tl/ratio_lo}{0.61}
\resdef{rev/units/tl/ratio_hi}{0.74}
\resdef{rev/units/tl/pct_lo}{26}
\resdef{rev/units/tl/pct_hi}{39}
\resdef{rev/units/maestro/bo/ratio}{0.91}
\resdef{rev/units/maestro/bo/p}{0.38}
\resdef{rev/budget/list_usd}{0.045}
\resdef{rev/agentdse/pool/runs_short_pct}{60}
\resdef{rev/cost/live/usd_lo}{0.038}
\resdef{rev/cost/live/usd_hi}{0.043}
\resdef{rev/rules/pool/runs}{378}
\resdef{rev/rules/pool/decisions}{3{,}129}
\resdef{rev/rules/pool/default_pct}{40}
\resdef{rev/rules/pool/positive_pct}{26}
\resdef{rev/rules/pool/omega_only_pct}{19}
\resdef{rev/agentdse/distinct_tasks}{119}
\resdef{rev/agentdse/task_settings}{131}
\resdef{rev/tl/floor_tasks}{11}
\resdef{rev/tl/tasks}{24}
\resdef{rev/hint/d}{$-$0.008}
\resdef{rev/hint/ci}{[$-$0.019, +0.004]}
\resdef{rev/fresh/drift/abs}{0.014}
\resdef{rev/fresh/drift/p}{0.072}
\resdef{rev/fresh/base/abs}{0.025}
\resdef{rev/fresh/base/p}{0.064}
\resdef{rev/fresh/base/seeds/word}{six}
\resdef{rev/pool/rf_below_mix/abs}{0.027}
\resdef{rev/cache/pool_mix/pct}{30}
\resdef{rev/hint/lo_abs}{0.019}
\resdef{rev/q3/mix/sched/d}{$-$0.002}
\resdef{rev/q3/mix/rand/d}{$-$0.013}
\resdef{rev/q3/mix/bora/d}{$-$0.024}
\resdef{rev/q3/mix/bora/cost}{0.11}
\resdef{rev/q3/mix/bandit/d}{$-$0.007}
\resdef{rev/q3/alexnet/sched/d}{$-$0.004}
\resdef{rev/q3/alexnet/sched/ci}{[$-$0.058, +0.052]}
\resdef{rev/q3/alexnet/rand/d}{$-$0.073}
\resdef{rev/q3/alexnet/rand/cost}{0.72}
\resdef{rev/q3/r50/sched/abs}{0.033}
\resdef{rev/q3/r50/sched/ci}{[+0.021, +0.045]}
\resdef{rev/q3/r50/rand/d}{+0.004}
\resdef{rev/q3/r50/rand/cost}{0.79}
\resdef{rev/q3/r50/sched/p_holm}{0.016}
\resdef{rev/fresh/tl/alexnet/base/abs}{0.162}
\resdef{rev/fresh/tl/r50/base/abs}{0.147}
\resdef{rev/fresh/tl/alexnet/base/rel}{47}
\resdef{rev/fresh/tl/alexnet/match}{62}
\resdef{rev/fresh/tl/r50/base/rel}{54}
\resdef{rev/fresh/tl/r50/match}{73}
\resdef{rev/tl/rel_lo}{47}
\resdef{rev/tl/rel_hi}{76}
\resdef{rev/q3/alexnet/sched/runs}{48}
\resdef{rev/q3/alexnet/sched/one_session_runs}{39}
\resdef{rev/q3/r50/sched/one_session_runs}{32}
\resdef{rev/q3/alexnet/bora/abs}{0.148}
\resdef{rev/q3/alexnet/bora/cost}{0.09}
\resdef{rev/q3/alexnet/bandit/d}{$-$0.058}
\resdef{rev/q3/b24/d}{$-$0.004}
\resdef{rev/q3/b96/d}{+0.009}
\resdef{rev/q3/sessions/b24}{1.40}
\resdef{rev/q3/sessions/b96}{3.34}
\resdef{rev/q3/a0_share/lo}{6}
\resdef{rev/q3/a0_share/hi}{49}
\resdef{rev/q3/sched/second/b48}{28}
\resdef{rev/q3/sched/second/b24}{16}
\resdef{rev/q3/sched/second/b96}{52}
\resdef{rev/q3/mix/calls/ours}{12.2}
\resdef{rev/q3/mix/calls/sched}{13.1}
\resdef{rev/q3/mix/calls/fewer_pct}{7}
\resdef{rev/q3/mix/calls/p}{$2\times10^{-9}$}
\resdef{rev/q3/schedules/p_holm_min}{0.078}
\resdef{rev/q3/schedules/pool_bound}{0.027}
\resdef{rev/q3/mix/bora/p_holm}{0.054}
\resdef{rev/q3/alexnet/bora/p_holm}{0.031}
\resdef{rev/q3/bandit/p_holm_min}{0.11}
\resdef{rev/q4/nocredit/d}{$-$0.007}
\resdef{rev/q4/noretire/d}{$-$0.004}
\resdef{rev/q4/placebo/abs}{0.114}
\resdef{rev/q4/placebo/seeds/word}{six}
\resdef{rev/q4/placebo/p_holm}{$1\times10^{-15}$}
\resdef{rev/q4/runs}{378}
\resdef{rev/q4/credit_runs}{42}
\resdef{rev/q4/rollback_runs}{181}
\resdef{rev/q2/pool/states}{270}
\resdef{rev/q2/pool/tasks}{45}
\resdef{rev/q2/pool/rho}{+0.013}
\resdef{rev/q2/pool/rho_ci}{[$-$0.076, +0.097]}
\resdef{rev/q2/pool/auc}{0.47}
\resdef{rev/q2/pool/auc_ci}{[0.43, 0.51]}
\resdef{rev/q2/pool/chosen}{0.000}
\resdef{rev/q2/live/states}{48}
\resdef{rev/q2/live/solved}{19}
\resdef{rev/q2/live/rho}{+0.101}
\resdef{rev/q2/live/rho_ci}{[$-$0.035, +0.230]}
\resdef{rev/q2/live/auc}{0.59}
\resdef{rev/q2/live/auc_ci}{[0.51, 0.68]}
\resdef{rev/q2/live/chosen}{+0.210}
\resdef{rev/q2/live/always_a1}{+0.012}
\resdef{rev/q2/live/always_a2}{+0.243}
\resdef{rev/q2/live/random}{+0.085}
\resdef{rev/q2/live/vs_a1/p_holm}{0.25}
\resdef{rev/h/hint/d}{$-$0.004}
\resdef{rev/h/hint/ci}{[$-$0.017, +0.009]}
\resdef{rev/h/nohint/n/word}{eleven}
\resdef{rev/h/nohint/n_pool/word}{seven}
\resdef{rev/h/nohint/n_hls/word}{four}
\resdef{rev/h/nohint/n_ahead/word}{seven}
\resdef{rev/h/nohint/p_holm_max_ahead}{0.048}

\graphicspath{{figures/}}

\hypersetup{
  pdftitle={\papertitle},
  pdfauthor={Xinhang Guo, Yujie Li, Chenyu Wang, Zishen Wan},pdfsubject={},pdfkeywords={}
}
\ifdefined\pdfsuppressptexinfo\pdfsuppressptexinfo=-1 \fi

\begin{document}
\bstctlcite{IEEEexample:BSTcontrol}
\title{\papertitle}
\author{\IEEEauthorblockN{Xinhang Guo\IEEEauthorrefmark{1},
Yujie Li\IEEEauthorrefmark{2},
Chenyu Wang\IEEEauthorrefmark{3},
Zishen Wan\IEEEauthorrefmark{4}\textsuperscript{,}\raisebox{0.45ex}{\scriptsize\ding{41}}\thanks{\raisebox{0.3ex}{\scriptsize\ding{41}}\,Corresponding author.}}
\IEEEauthorblockA{\IEEEauthorrefmark{1}\textit{University of California, Los Angeles} \quad
\IEEEauthorrefmark{2}\textit{Georgia Institute of Technology} \quad
\IEEEauthorrefmark{3}\textit{Harvard University} \quad
\IEEEauthorrefmark{4}\textit{Columbia University}\\
Email: xinhangguo@ucla.edu, yli3821@gatech.edu, chenyu\_wang@seas.harvard.edu, zishen.wan@columbia.edu}}
\maketitle

\begin{abstract}
Large language models (LLMs) can guide hardware design-space exploration, but their usefulness varies across search states. Some LLM invocations offer little improvement over continued numerical optimization and consume tokens without meaningfully advancing the search. The challenge is to determine whether, and how much, LLM guidance improves search quality under the same evaluation budget. We present \sys, which schedules bounded LLM interventions based on observed search progress and the remaining budgets. At each checkpoint, it chooses among continued numerical search, one-shot LLM guidance, and a bounded agent session, and reuses the returned guidance in later rounds. On \res{eval/tl/n_workloads/word} live Timeloop workloads, \sys raises anytime quality over Bayesian optimization (BO) on every task, by \res{rev/tl/rel_lo}--\res{rev/tl/rel_hi}\,\% per workload, and final designs are \res{rev/units/tl/pct_lo}--\res{rev/units/tl/pct_hi}\,\% better than BO's in energy, cycles, area, or their combination. Compared with a recent LLM-agent method, \sys reaches similar mean quality at \res{eval/agentdse/all/ours_m/cost_saving_pct}\,\% lower LLM cost. These results show that selective LLM guidance makes design-space exploration better than numerical search alone and cheaper than agent-driven search.
\end{abstract}

\section{Introduction}
\label{sec:introduction}

Hardware design-space exploration (DSE) searches over hardware design choices, such as kernel parameters and synthesis directives, to optimize performance under resource constraints.
Nevertheless, costly hardware compilation, synthesis, or simulation limits the number of candidates that can be evaluated in a practical timeframe~\cite{schafer2020hlsdse,sohrabizadeh2022autodse}.
Within a fixed time budget, numerical optimizers use previously measured outcomes to direct searches and select promising candidates~\cite{hutter2011sequential,mehrabi2020bayesian,krishnan2022autopilot}.
However, they primarily rely on numerical observations, while task descriptions, source code, and tool reports provide additional information about constraints and performance bottlenecks.
Large language models (LLMs) can interpret this information~\cite{tschand2026genai,prakash2026quarch,wang2026archeval,tschand2026hawkeye,zheng2026lace}, motivating recent DSE systems that delegate part or all of the search to LLMs or LLM agents~\cite{wang2025llmdse,li2025idse,wang2026agentdse,bhandwaldar2026agentfactories}.

LLMs with recent agent tools help to direct DSE search. An \emph{LLM agent session} is one of two ways an LLM is involved in the DSE process. The other is one-shot guidance. In a session, an LLM iteratively proposes designs and receives evaluation feedback, consuming tokens and design evaluations.
Existing approaches invoke LLMs throughout the search or use stagnation or uncertainty triggers or trust gating~\cite{cisse2025bora,zhou2026trust}.
However, an LLM intervention that improves the current best design may still offer no advantage over continued numerical optimization under the same evaluation budget.
The key question is how to determine whether the next use of LLM guidance provides additional benefit under an equal evaluation budget.

\begin{figure}[t]
  \centering
  \includegraphics[width=\linewidth]{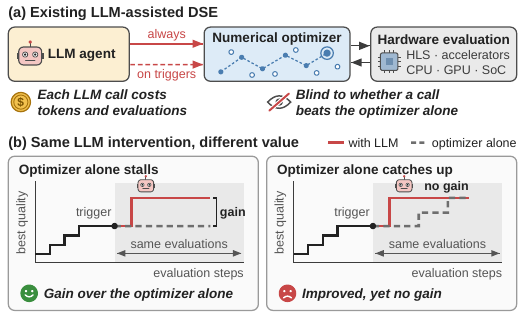}
  \caption{(a) Existing LLM-assisted DSE.
  (b) Schematic comparisons under equal evaluation allowances.
  The same intervention improves the incumbent in both cases, but
  adds a gain only when continued numerical search
  does not catch up. Inference cost is incurred in both cases.}
  \label{fig:intro}
  \vspace{-10pt}
\end{figure}

Fig.~\ref{fig:intro} illustrates this problem. After the same stagnation and at the same token cost, the same intervention gains if the optimizer alone stalls and gains nothing if it catches up (Fig.~\ref{fig:intro}b). A run never observes what the optimizer alone would reach, and existing methods intervene blind to it (Fig.~\ref{fig:intro}a).
On \res{forks/n_kernels} HLSyn kernels (Section~\ref{sec:motivation}), a DeepSeek agent session improves the best design in \res{forks/out/improved/pct}\,\% of \res{forks/out/n} search states but ends ahead of continued Bayesian optimization (forest BO) in only \res{forks/out/ahead/pct}\,\%. A session averages \res{forks/cost/tokens_k}k tokens.
Improvement of the best design thus overstates what an intervention adds.
Whether and how much to intervene must be judged by this gain, not by improvement.

To address this problem, we present \sys, a framework that allocates LLM effort using an estimate of its benefit over continued numerical optimization.
At each checkpoint, the controller estimates the additional search gain of each LLM action and uses these estimates together with the remaining evaluation and LLM budgets to choose whether and how the LLM should intervene.
This makes both the timing and depth of LLM involvement adaptive to the search state. Its allocation can be frozen into a fixed schedule without detectable loss (Section~\ref{sec:allocation}).
Each LLM agent session contributes candidate designs and reusable guidance. The guidance informs later numerical search and can raise the validity of its proposals.
Across \res{eval/setup/n_tasks} tasks spanning ten DSE benchmarks with different hardware exploration spaces, we show that selective, bounded LLM interventions improve search quality on live simulators and cost less in model API calls than more frequent LLM involvement.

Our main contributions are as follows:
\begin{itemize}
  \item \textbf{We propose \sys}, a DSE framework whose controller chooses at each checkpoint among numerical search, one-shot LLM guidance, and a bounded agent session, given the search's progress and the remaining evaluation and LLM budgets.

  \item \textbf{We measure what an LLM intervention adds} over continued numerical search with paired forks under equal evaluation budgets: an agent session improves the best design in \res{forks/out/improved/pct}\,\% of \res{forks/out/n} forks but ends ahead in \res{forks/out/ahead/pct}\,\% (Section~\ref{sec:motivation}).

  \item \textbf{We identify what makes LLM intervention effective}
  through whole-run controls on pools: a few sessions retain the
  observed gains, and \sys's allocation can be fixed in advance.

  \item \textbf{We evaluate \sys on ten benchmarks}: it raises anytime quality over BO alone by \res{rev/tl/rel_lo}--\res{rev/tl/rel_hi}\,\% on \res{eval/tl/n_workloads/word} live Timeloop workloads, shows no detectable difference from AgentDSE~\cite{wang2026agentdse} at \res{eval/agentdse/all/ours_m/cost_saving_pct}\,\% lower LLM cost, and significantly exceeds \res{rev/h/nohint/n_ahead/word} of \res{rev/h/nohint/n/word} LLM-based optimizers on pools with equal task information.
\end{itemize}

\section{Background and Motivation}
\label{sec:background}

\subsection{LLM Guidance and Runtime Control}
\label{sec:related}

Numerical DSE selects designs with bottleneck
analysis~\cite{sohrabizadeh2022autodse}, BO~\cite{mehrabi2020bayesian},
or learned predictors~\cite{sohrabizadeh2022gnndse,sohrabizadeh2023harp},
transfers knowledge across tasks~\cite{kwon2020transfer,ferretti2020leveraging},
or recommends a search algorithm per benchmark~\cite{xu2026soberdse}.
LLM-based approaches propose and refine
designs~\cite{wang2025llmdse,li2025idse,wang2026agentdse,bhandwaldar2026agentfactories,xiong2026paretopilot,zhu2026agenticdse}
or enhance BO initialization, modeling, and
sampling~\cite{liu2024llambo,lemoe2025}. These advances improve how
task information is used to generate or score designs.

Guidance-control methods regulate how knowledge affects an ongoing search.
$\pi$BO weights acquisition functions with decaying user
priors~\cite{hvarfner2022pibo}. HypBO combines hypothesis-guided local
search with global BO~\cite{cisse2024hypbo}. Trust-aware BO regulates
intervention through a probabilistic trust schedule and surrogate
filtering~\cite{zhou2026trust}.

BORA is a closely related runtime controller: it switches among BO,
LLM-proposed points, and LLM selection of BO candidates using
uncertainty, plateaus, and past intervention outcomes, while considering
computation and API limits~\cite{cisse2025bora}.
The remaining question is what an intervention adds over numerical
continuation with the same evaluation allowance, and at what inference
cost. \sys combines a heuristic estimate of this benefit with resource
checks to select numerical search, one-shot guidance, or bounded
tool-using sessions. Section~\ref{sec:value} tests this estimate. Returned focus regions and parameter preferences
temporarily reweight later numerical proposals, with separate feedback
for action values and advice retirement.

\subsection{When Is an Intervention Worthwhile?}
\label{sec:motivation}

We examine the trade-off between an intervention and continued numerical
search using offline \emph{paired checkpoint forks}.
We collect \res{forks/n_rows} checkpoints from \res{forks/n_runs}
BO runs on \res{forks/n_kernels} HLSyn kernels~\cite{bai2023hlsyn},
with \res{forks/n_seeds} seeds each. Of these,
\res{forks/n_rows_a2} have at least eight evaluations remaining.
At each eligible checkpoint, one branch runs an agent session followed
by numerical search as needed to fill an eight-evaluation window.
The other uses numerical search alone for the same window.
All checkpoints have a feasible incumbent. The paired gain is
$\Delta=\log(J_{\mathrm{BO}}/J_{\mathrm{agent}})$, where the objectives
are the best feasible values at the window's end. Positive gain favors
the agent on these minimization tasks. This study evaluates
agent sessions.

\textbf{Observation 1: early interventions have mixed outcomes.}
At the first checkpoint, the mean paired gain is
$\res{forks/r1/mean}$, but the median is $\res{forks/r1/median}$
and only \res{forks/r1/pos_pct}\,\% of the \res{forks/r1/n} gains
are positive. The larger mean does not imply that
most early interventions help.

\textbf{Observation 2: stagnation is an incomplete indicator.}
Among later checkpoints, only \res{forks/stall/pos_pct}\,\% of
\res{forks/stall/n} intervention branches outperform continued BO after
at least two consecutive numerical steps without improvement, compared
with \res{forks/nostall/pos_pct}\,\% of \res{forks/nostall/n} otherwise.
Their mean paired gains are $\res{forks/stall/mean}$ and
$\res{forks/nostall/mean}$, respectively. Most interventions after
stagnation therefore do not beat the numerical continuation in this
study (Fig.~\ref{fig:intro}). These summaries are descriptive: checkpoints from the same run
are repeated observations, and the difference between groups does not
establish a causal effect of stagnation.

These forks separate improvement over the incumbent from the additional
benefit of replacing numerical search. At runtime, only the selected
action executes, so the continuation alternative must be estimated.
We therefore evaluate both local intervention value and full-run
allocation, including controls that vary intervention type, amount,
and timing (Section~\ref{sec:allocation}).

\section{The \sys Framework}
\label{sec:method}

\begin{figure*}[!t]
  \centering
  \includegraphics[width=0.85\textwidth]{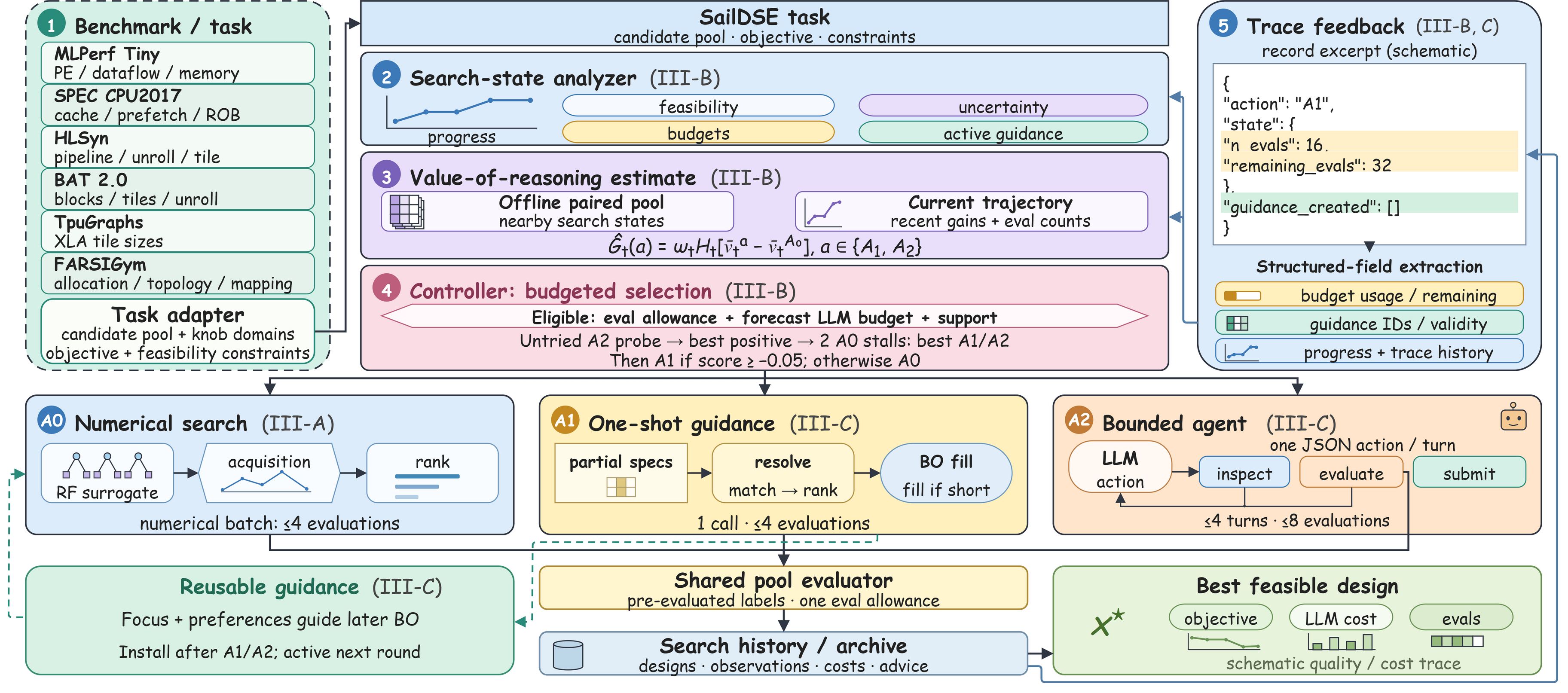}
  \caption{Overview of \sys in the pool-backed, forest-BO setting.
  The default uses mixture BO without offline experience. Paired
  evidence is optional. Live benchmarks query simulators. State analysis,
  action selection, and guidance feedback follow the same flow.
  The log and small plots are schematic.}
  \label{fig:framework}
\end{figure*}

\sys allocates evaluations and LLM resources among numerical search
($A_0$), one-shot guidance ($A_1$), and bounded agent sessions ($A_2$)
(Fig.~\ref{fig:framework}). At each checkpoint, it summarizes the
search state, estimates intervention value relative to numerical
continuation, and applies resource checks and fixed selection rules.
Only the selected action is executed. Its outcomes update the estimates,
and returned guidance can bias later numerical rounds without another call.
All actions share an evaluator, archive, and evaluation budget.
Each decision and its execution form a \emph{round} $t$: $A_0$ and $A_1$
use up to four evaluations, and $A_2$ up to eight. Model turns are
counted separately.

\subsection{Numerical Search Backbone}
\label{sec:base}

The numerical backbone advances search between interventions and
provides a reference for estimating their additional value. It ranks
untested designs using measurements shared by all actions. Pools
provide finite candidate sets. Live adapters generate random designs,
neighbors of the best observed designs, and candidates matching
guidance or suggestions. Evaluations return an objective to minimize,
validity, and resource feasibility. Queried outcomes train the surrogate
and update the incumbent. Infeasible designs can inform prediction but
cannot become incumbents. Agents can inspect surrogate predictions
without spending evaluations.

Forest BO models the log objective with a random forest and estimates
feasibility separately. With a feasible incumbent, its acquisition score
is $\alpha_t(x)=\mathrm{EI}_t(x)p_t^{\mathrm f}(x)$: expected improvement
over the best feasible log objective~\cite{jones1998ego}, multiplied by
predicted feasibility. Predictive standard deviation replaces EI until
a feasible design is found. Valid, finite, positive objectives train
the log-objective model. Timeloop replaces exactly zero target
distances with $10^{-5}$ to keep logarithmic progress defined.

The default mixture BO weights the forest and two Gaussian processes
by cross-validation and refits between numerical proposals. The forest
reference selects batches from one score snapshot, downweighting nearby
candidates after each choice. Both avoid reevaluation through the archive
and use current-run measurements without a transferred objective
predictor. Optional intervention-value experience is separate from
objective prediction.

\subsection{Adaptive LLM Intervention}
\label{sec:timing}

An intervention spends evaluations that numerical search could
otherwise use. The controller therefore compares their estimated
gains over a common horizon $H_t$: eight evaluations, reduced to four
when only one full numerical round remains. A state analyzer supplies
progress, feasibility, surrogate uncertainty, remaining resources,
and active guidance without a model call.

\textbf{Estimating intervention value.}
Progress is the decrease in the best feasible log objective, with a
$0.5$ bonus for finding the first feasible design. To compare actions
that use different numbers of evaluations, we subtract forecast
numerical progress and estimate excess progress per evaluation.
Let $\hat b_t$ be the \emph{BO forecast} of numerical progress per
evaluation. For step $i$, $a_i$, $t_i$, and $n_i$ denote its action,
round, and evaluation count, and $g_i$ includes progress and any delayed
guidance credit assigned by the current checkpoint
(Section~\ref{sec:execution}). Using the forecast recorded at selection
and discounting older steps gives
\begin{equation}
  \bar v_t^a=
  \frac{n_0\pi_t^a+
    \sum_{i:\,a_i=a}\gamma^{d_i}(g_i-n_i\hat b_{t_i})}
       {n_0+\sum_{i:\,a_i=a}\gamma^{d_i}n_i}.
  \label{eq:rate}
\end{equation}
Here $d_i=\max(t-t_i-1,0)$, $\gamma=0.7$, and $n_0=4$ gives the prior
the weight of four evaluations. The prior rate $\pi_t^a$ is zero for
$A_0$ and, for an intervention, its current prior gain divided by $H_t$.
The intervention score projects the rate difference onto the common
horizon:
\begin{equation}
  \widehat G_t(a)=\omega_tH_t
       (\bar v_t^a-\bar v_t^{A_0}),
  \qquad a\in\{A_1,A_2\}.
  \label{eq:gain}
\end{equation}
The default uses zero intervention priors and no offline experience.
Its BO forecast comes from the surrogate's batch EI, scaled to the
horizon, capped by estimated remaining improvement, and divided by
$H_t$. It is zero when no usable EI is available. Optional paired
comparisons at similar states inform both prior gains and BO forecasts,
with coarser statistics as a fallback. The reference experience
configuration excludes the target kernel family.

The time weight $\omega_t\in[0.05,1]$ is the remaining evaluations minus
half the horizon, divided by the initial search allowance and clipped
to this interval. This positive weight preserves score signs and ordering.
It affects rule~(iv)'s fixed $-0.05$ tolerance: smaller weights permit
more negative intervention gains before time weighting. The score is
heuristic. The numerical alternative is estimated, not executed at runtime.

\begin{figure}[!t]
  \centering
  \includegraphics[width=0.85\columnwidth]{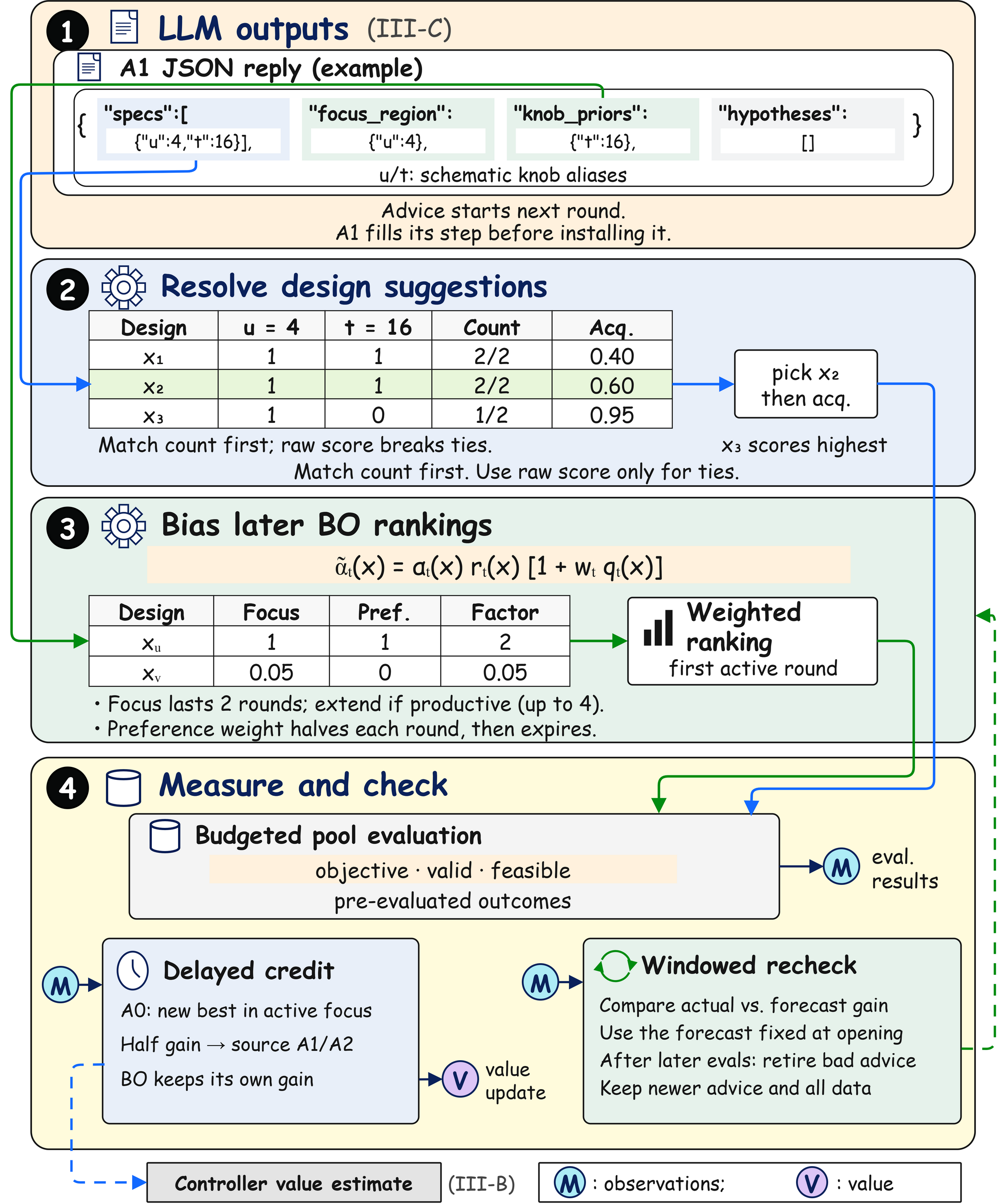}
  \caption{Guidance resolution, reuse, and feedback in a pool-backed
  example. Condition-match count precedes acquisition. JSON fields,
  parameter names, and values are schematic. Feedback separately
  updates intervention values and retires advice. The recheck uses
  the corrected BO rate fixed at window opening.}
  \label{fig:guidance}
\end{figure}

\textbf{Eligibility and selection.}
An intervention must be available and fit the remaining evaluation
allowance: four evaluations for $A_1$ and eight for $A_2$.
Recorded LLM spending plus forecast cost must fit the LLM budget.
This admits actions by expected cost, so realized spending can exceed
the budget.

After eligibility checks, the controller applies the following priority:
(i) probe an untried $A_2$,
(ii) otherwise, take the intervention with the highest positive score,
(iii) if none is positive and the two immediately preceding rounds
were $A_0$ rounds with progress at most $10^{-9}$ each, take the
highest-scoring eligible intervention,
(iv) otherwise, take $A_1$ when eligible and its score is at least
$-0.05$, and
(v) failing these tests, take $A_0$.
If no intervention is eligible, the controller directly takes $A_0$.
Probing gathers initial evidence. The probe, stall trigger, and default
tolerance can select interventions with nonpositive scores.

\subsection{Intervention Execution and Persistent Guidance}
\label{sec:execution}
\label{sec:agent}

An intervention can provide candidates for immediate evaluation and
advice for subsequent rounds. We retain its measurements in the shared
archive and reuse its advice as a temporary ranking bias, with decay
and outcome checks to limit its persistence (Fig.~\ref{fig:guidance}).
Both LLM actions receive the objective, constraints, legal parameter
values, benchmark-specific task text, and a compact search brief.

\textbf{Executing and resolving suggestions.}
$A_1$ makes one model call. Its suggestions are resolved and evaluated
first. BO fills unused slots in the four-evaluation round, after which
returned guidance is installed. $A_2$ alternates up to four model turns
with tool feedback and uses at most eight evaluations. Each turn issues
one JSON action: inspect the surrogate, query observed designs, count
matching candidates, evaluate suggestions, or submit guidance.
These are alternative actions. If the session evaluates nothing, BO
takes a fallback step. Otherwise, BO does not fill its unused quota.
Unspent global evaluations remain available for later rounds.
New guidance takes effect from the next round.

To turn partial suggestions into testable designs, the resolver ranks
distinct, untested candidates by condition-match count, then raw
acquisition with tiny random tie-breaking noise. In
Fig.~\ref{fig:guidance}, stage~2, $x_1$ and $x_2$ match both conditions,
so acquisition selects $x_2$, while $x_3$ loses with only one match despite
its higher score. The evaluator determines feasibility. Invalid returned
evaluations consume allowance. Calls and tokens are recorded separately.

\textbf{Reusing guidance.}
\label{sec:guidance}
Advice can influence later search without another model call. Following
prior-guided BO~\cite{hvarfner2022pibo}, we implement focus regions and
parameter preferences as soft acquisition weights:
\begin{equation}
  \widetilde\alpha_t(x)=\alpha_t(x)r_t(x)
        [1+w_tq_t(x)].
  \label{eq:guidance}
\end{equation}
Here $q_t(x)$ is the fraction of satisfied preferences, $w_t$ their
strength, and $r_t(x)$ the focus factor. When a full focus match exists,
$r_t$ is one inside the region and $0.05$ outside. Otherwise, it is
$0.2$ plus $0.8$ times the fraction of matched focus conditions.
Without a focus, $r_t=1$, and without preferences, $q_t=0$.
These factors change rankings without removing candidates.
At $w_t=1$, the preferred full match in Fig.~\ref{fig:guidance}, stage~3,
receives a factor of two. The nonpreferred outside design receives $0.05$.

A focus lasts two rounds. On its final active round, a valid focus
extends by one round if the preceding round produced the current
incumbent under its guidance, up to four rounds after submission.
It retires on expiry, exhaustion, or an observed feasible fraction below
$25\%$ after at least four guided BO evaluations. Preferences start at
one, halve each round, and retire below $0.1$. Empty fields retain advice. Open
hypotheses may enter briefs but not scores.

\textbf{Feeding outcomes back.}
Outcome feedback separates action-value updates from advice retirement.
When an $A_0$ round ends with a new incumbent inside an active focus,
half its progress is heuristically added to the source intervention's
$g_i$, while $A_0$ retains full progress.
A separate recheck compares cumulative intervention and subsequent BO
progress, excluding delayed credit, against the corrected BO rate
$\hat b_t+\bar v_t^{A_0}$, frozen at opening and multiplied by
evaluations used. It closes after the opening $H_t$ evaluations or
at the next intervention. A deficit above $0.05$ schedules source-advice
retirement only if that intervention created guidance and
post-intervention evaluations occurred, preserving newer replacements
and all observations.

\section{Experimental Evaluation}
\label{sec:evaluation}

\subsection{Experimental Setup}
\label{sec:setup}

\textbf{Benchmarks.}
We evaluate \sys on \res{eval/setup/n_tasks} tasks from ten benchmarks (Table~\ref{tab:inputs}).
Three benchmarks evaluate designs with live simulators. Timeloop in ArchGym~\cite{krishnan2023archgym} models a 26-parameter accelerator. Eight tasks for each of \res{eval/tl/n_workloads/word} workloads minimize energy, cycles, area, or their combination against a target. MAESTRO has ten GEMM layers scored by energy-delay product (EDP), and AnalogGym ten circuits in ngspice scored by their distance to specification.
The other seven use pre-evaluated design pools, where an evaluation is a look-up. ForgeHLS is evaluated with and without resource limits, and the other six pools form the \emph{pool suite} (\res{eval/setup/pool_tasks} tasks).

\begin{table}[t]
  \caption{LLM inputs per benchmark (besides objective, constraints, parameter values, and a search brief)}
  \label{tab:inputs}
  \centering\scriptsize
  \setlength{\tabcolsep}{1.5pt}
  \begin{tabular}{@{}lll@{}}
  \toprule
  Benchmark & Task-specific text & Our hint (1--2 sentences) on \\
  \midrule
  Timeloop~\cite{parashar2019timeloop} & architecture, constraint files, notes & mapping constraints \\
  MAESTRO~\cite{kwon2020maestro} & mapping rules, design heuristics & memory levels, tiling \\
  AnalogGym~\cite{li2024analoggym} & topology, testbench, specs, netlist & circuit sizing \\
  HLSyn~\cite{bai2023hlsyn} & kernel source, pragma semantics & HLS reasoning \\
  ForgeHLS~\cite{peng2025forgehls} & kernel source & pipelining, unrolling \\
  MLPerf Tiny~\cite{banbury2021mlperf,mei2021zigzag} & layer listing & dataflow, buffers \\
  FARSIGym~\cite{boroujerdian2023farsi} & task graph, topology listing & critical path, IP slots \\
  SPEC CPU2017~\cite{gober2022champsim} & program description & caches, prefetchers \\
  BAT~2.0~\cite{torring2023towards} & kernel source, GPU model & block size, occupancy \\
  TpuGraphs~\cite{phothilimthana2023tpugraphs} & kernel operations, shapes & tile sizes \\
  \bottomrule
  \end{tabular}
\end{table}

\textbf{Protocol.}
Each run uses \res{eval/setup/evals} design evaluations: \res{eval/setup/init} random initial designs, shared by all methods for each task and seed, and \res{eval/setup/search} search evaluations, with \res{eval/setup/seeds/word} seeds unless stated.
HLSyn is the development benchmark: the controller constants were set on it and held fixed, and its kernels supply the offline experience.
The default configuration uses DeepSeek V4.1 Flash and mixture BO without offline experience. Comparisons on forest BO use that experience, and those marked Haiku use Claude Haiku 5.5.
A run's LLM budget is \$0.50 at nominal prices of \$2 and \$10 per million input and output tokens, about \$\res{rev/budget/list_usd} at the list price of the default LLM.
Identical requests from different configurations on one task and seed shared a stored reply (\res{rev/cache/pool_mix/pct}\,\% of the default's pool calls), except in runs marked \emph{fresh}.

\textbf{Baselines.}
We compare \sys with its BO backbone alone, with AgentDSE~\cite{wang2026agentdse} in its authors' harness with the same LLM and \res{eval/setup/search} submissions after the initial designs, and with \res{eval/table/n_search} numerical methods on the task's single objective: GP-BO, BoTorch, SMAC3, and TPE~\cite{mehrabi2020bayesian,balandat2020botorch,lindauer2022smac3,bergstra2011algorithms}, AutoDSE-style coordinate search~\cite{sohrabizadeh2022autodse} (no bottleneck reports), and ten metaheuristics, among them NSGA-II~\cite{deb2002fast} and CMA-ES~\cite{hansen2001completely}.
We did not run trust-aware BO~\cite{zhou2026trust} (no public code) or LLM-DSE~\cite{wang2025llmdse} and iDSE~\cite{li2025idse} (not ported in time).

\textbf{Metrics.}
Best-so-far quality is the ratio of a reference objective to the best feasible objective found so far, and zero before the first feasible design.
The reference is the best feasible design of a pool or, on the live benchmarks, the best objective of any run or reference search, fixed after an experiment's runs.
Anytime quality averages this ratio over all \res{eval/setup/evals} evaluations, and final quality is its last value.
On Timeloop the objective is ArchGym's distance to a target, so on the \res{rev/tl/floor_tasks} of \res{rev/tl/tasks} tasks whose target is reachable, anytime quality is the share of evaluations after the target is met.
The unit of analysis is the task. We average its seeds, test paired differences with a two-sided exact Wilcoxon signed-rank test over tasks, and report 95\,\% confidence intervals (CIs) from a bootstrap over tasks.
A $p_{\mathrm{H}}$ is Holm-corrected within an experiment and $p$ is unadjusted. Verdicts follow the test, as an interval can exclude zero without a rejection.

\subsection{Q1: Does the Framework Improve Hardware DSE?}
\label{sec:main-results}

\begin{figure}[t]
  \centering
  \includegraphics[width=\columnwidth]{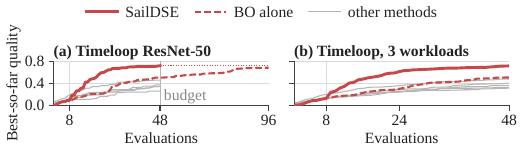}
  \caption{Mean best-so-far quality on Timeloop: (a)~ResNet-50, BO continued to 96 evaluations (dotted: \sys's final quality), (b)~mean of three workloads.
  Gray: random search and ArchGym's agents (own initial designs).}
  \label{fig:converge}
\end{figure}

\textbf{Live simulators.}
\sys improves anytime quality over its BO backbone on every task of the three Timeloop workloads ($p=$~\res{eval/tl/alexnet/mix/p} per workload, Fig.~\ref{fig:converge}), by \res{eval/sys/tl/gain_lo}--\res{eval/sys/tl/gain_hi} or \res{eval/sys/tl/rel_lo}--\res{eval/sys/tl/rel_hi}\,\%.
Re-runs of AlexNet and ResNet-50 with fresh LLM replies gain \res{rev/fresh/tl/alexnet/base/abs} and \res{rev/fresh/tl/r50/base/abs} (\res{rev/fresh/tl/alexnet/base/rel}\,\% and \res{rev/fresh/tl/r50/base/rel}\,\%), again on every task.
The final design's minimized metric (energy, cycles, area, or their combination) is \res{rev/units/tl/ratio_lo}--\res{rev/units/tl/ratio_hi}$\times$ that of BO alone (geometric mean per workload).
In the median run, BO needs at least \res{eval/sys/tl/match_min} evaluations on ResNet-50, and more than 96 on the other two, to reach the \res{eval/setup/evals}-evaluation quality of \sys (re-runs: \res{rev/fresh/tl/alexnet/match} on AlexNet, \res{rev/fresh/tl/r50/match} on ResNet-50).
LLM calls add \$\res{rev/cost/live/usd_lo}--\res{rev/cost/live/usd_hi} and \res{eval/cost/model_s_lo}--\res{eval/cost/model_s_hi}\,s per run, the time of \res{eval/cost/alexnet/model_evals}, \res{eval/cost/resnet50/model_evals}, and \res{eval/cost/mobilenetv2/model_evals} valid evaluations on AlexNet, ResNet-50, and MobileNet-v2.
At equal total runtime, BO is given the extra evaluations that this LLM time would buy. \sys then ends with the better design in \res{eval/cost/resnet50/equal_time_wins} and \res{eval/cost/mobilenetv2/equal_time_wins} of \res{eval/cost/runs_per_workload} runs on the latter two (worse in \res{eval/cost/resnet50/equal_time_losses} and \res{eval/cost/mobilenetv2/equal_time_losses}), but not detectably on AlexNet (\res{eval/cost/alexnet/equal_time_wins} to \res{eval/cost/alexnet/equal_time_losses}).

On MAESTRO, the anytime gain is \res{eval/maestro/mix/abs} (CI \res{eval/maestro/mix/ci}, $p=$~\res{eval/maestro/mix/p}), but the final EDP is not distinguishable from BO's (\res{rev/units/maestro/bo/ratio}$\times$, $p=$~\res{rev/units/maestro/bo/p}).
The gain rests on design heuristics in the benchmark's task text: without them, \sys on forest BO gains \res{eval/maestro/noadvice/abs} ($p=$~\res{eval/maestro/noadvice/p}), not \res{eval/maestro/rf/abs}.
On AnalogGym, the gain is \res{eval/analog/mix/abs} ($p=$~\res{eval/analog/mix/p}).

\textbf{Design pools.}
On the pools, gains are smaller and uneven: with mixture BO, the pool-suite gain of \res{eval/pool/mix/abs} (CI \res{eval/pool/mix/ci}, $p=$~\res{eval/pool/mix/p}) is not detectable. Only FARSIGym and ForgeHLS with limits gain significantly (Table~\ref{tab:main-results}).
A re-run with fresh LLM replies (\res{rev/fresh/base/seeds/word} seeds) scores \res{rev/fresh/drift/abs} higher ($p=$~\res{rev/fresh/drift/p}) and \res{rev/fresh/base/abs} above mixture BO ($p=$~\res{rev/fresh/base/p}): two runs of one configuration differ by about as much as this gain.
With forest BO, which alone scores \res{rev/pool/rf_below_mix/abs} below mixture BO, the gain is \res{eval/pool/rf/abs} (CI \res{eval/pool/rf/ci}, $p=$~\res{eval/pool/rf/p}), and \res{eval/pool/rf_unseen/abs} on the five pools not used for development.
In final quality, BO alone is no lower in \res{eval/table/fin_bo_ge/word} of eight pool settings.

\begin{table}[t]
  \caption{Anytime and final quality (\res{eval/setup/evals} evaluations, \res{eval/setup/seeds/word} seeds, $n$ tasks)}
  \label{tab:main-results}
  \centering\scriptsize
  \setlength{\tabcolsep}{2.2pt}
  \begin{tabular}{@{}l@{\hspace{6pt}}r@{\hspace{7pt}}cccc@{\hspace{9pt}}cc@{}}
\toprule
 & & \multicolumn{4}{c}{Anytime quality} & \multicolumn{2}{c}{Final quality} \\
\cmidrule(r{7pt}){3-6}\cmidrule{7-8}
Benchmark & $n$ & \shortstack{Best\\non-LLM$^{\ast}$} & \shortstack{Agent\\DSE$^{\dagger}$} & \shortstack{BO\\alone} & Ours & Ours & \shortstack{Ours\\$-$\,BO} \\
\midrule
\textit{Timeloop, 3 workloads} & 24 & 0.334\smash{$^{\ddagger}$} & $\dagger$ & 0.303 & \textbf{0.501} & 0.715 & \textbf{+0.210} \\
Timeloop AlexNet & 8 & 0.390 & 0.601 & 0.349 & \textbf{0.526} & 0.742 & \textbf{+0.183} \\
MAESTRO & 10 & 0.313 & 0.363 & 0.398 & \textbf{0.494} & 0.749 & +0.060 \\
AnalogGym & 10 & 0.447 & 0.513 & 0.434 & \textbf{0.465} & 0.593 & +0.037 \\
\addlinespace[2pt]
HLSyn & 18 & 0.610 & 0.663 & 0.639 & 0.649 & 0.818 & $-$0.046 \\
ForgeHLS & 24 & 0.768 & 0.766 & 0.783 & 0.785 & 0.955 & $-$0.009 \\
ForgeHLS, limits\smash{$^{\S}$} & 16 & 0.615 & 0.757 & 0.741 & \textbf{0.774} & 0.942 & $-$0.006 \\
MLPerf Tiny & 8 & 0.835 & 0.880 & 0.872 & 0.870 & 0.989 & $-$0.003 \\
FARSIGym & 7 & 0.464 & 0.541 & 0.511 & \textbf{0.616} & 0.805 & +0.078 \\
SPEC CPU2017 & 4 & 0.963 & 0.966 & 0.969 & 0.965 & 0.996 & $-$0.004 \\
BAT 2.0 & 20 & 0.760 & 0.788 & 0.766 & 0.763 & 0.899 & +0.002 \\
TpuGraphs & 6 & 0.803 & 0.686 & 0.775 & 0.751 & 0.983 & $-$0.011 \\
\midrule
\textit{Pool suite} & 63 & 0.708 & 0.738 & 0.729 & 0.739 & 0.891 & $-$0.005 \\
\bottomrule
\end{tabular}
\\[2pt]
  \parbox{\columnwidth}{\scriptsize Ours: \sys on mixture BO. BO alone: its backbone. Bold: ours significantly above BO alone (exact Wilcoxon over tasks, $p<0.05$, unadjusted). Italic aggregate rows: $p=$~\res{eval/table/tl3/any/p} and $p=$~\res{eval/pool/mix/p} (anytime).
  No pool difference in final quality is significant.
  $^{\ast}$Best of \res{eval/table/n_search} numerical methods per row (\res{eval/table/n_search_analog} on AnalogGym), chosen after the runs. $^{\ddagger}$Best of the five run on all three workloads.
  $^{\dagger}$AlexNet only.
  $^{\S}$Limits for ours and BO only.}
\end{table}

\textbf{Agent-driven search.}
Relative to AgentDSE, \sys spends \res{eval/agentdse/all/ours_m/cost_saving_pct}\,\% less on LLM calls, at list prices, across the \res{eval/agentdse/all/n_benchmarks/word} settings of Table~\ref{tab:main-results}. On the pool suite, a run costs \$\res{eval/ours_m/usd} with \res{eval/ours_m/calls} calls, against \$\res{eval/agentdse/usd} with \res{eval/agentdse/calls}.
The mean quality difference, \res{eval/agentdse/all/ours_m/d} (CI \res{eval/agentdse/all/ours_m/ci}) over the \res{rev/agentdse/task_settings} task--setting pairs of Table~\ref{tab:main-results} (\res{rev/agentdse/distinct_tasks} distinct tasks), is not detectable.
Per setting, no test survives Holm correction. AgentDSE has the higher mean on Timeloop AlexNet, the only Timeloop workload it ran on (\res{eval/tl/alexnet/agentdse_lead/abs}, $p=$~\res{eval/tl/alexnet/agentdse_lead/p}, final quality \res{eval/tl/alexnet/agentdse_final} against \res{eval/tl/alexnet/ours_m_final}), and on AnalogGym (\res{eval/agentdse/set/analog/abs}, $p=$~\res{eval/agentdse/set/analog/p}, final quality \res{eval/table/analog/fin_agent} against \res{eval/table/analog/fin_ours}).
It receives the same task text and hints (verified in code on live benchmarks, documented for pools). Its repeated submissions count against its budget (fewer than \res{eval/setup/evals} distinct designs in \res{rev/agentdse/pool/runs_short_pct}\,\% of its pool runs), which can understate its quality.

\textbf{Other optimizers.}
BO is a strong backbone: alone, it exceeds the best non-LLM method of a setting in \res{eval/table/bo_above_nl_pools/word} of eight pool settings and on MAESTRO (Table~\ref{tab:main-results}). On Timeloop and AnalogGym it does not, and \sys exceeds both. That method exceeds \sys only on \res{eval/table/nl_ahead_names}.
For \res{rev/h/nohint/n/word} LLM-based optimizers adapted to the pool protocol with Haiku (\res{rev/h/nohint/n_pool/word} on the pool suite, \res{rev/h/nohint/n_hls/word} on HLSyn)~\cite{xu2026llmmh,xu2026mpmllm4dse,yin2024adollm,mahammadli2024sllmbo,yan2023lcda,fu2025gem5copilot,yang2024opro,schwanke2026hollm,xu2026lbmcts,liu2026chipletbo,liu2024llambo}, we reran \sys on forest BO without our hints, so both sides get the same task information.
\sys has a higher mean than each, significantly for \res{rev/h/nohint/n_ahead/word} ($p_{\mathrm{H}}\le$~\res{rev/h/nohint/p_holm_max_ahead}) but not for ADO-LLM~\cite{yin2024adollm}, HOLLM~\cite{schwanke2026hollm}, LLAMBO~\cite{liu2024llambo}, and LLM-guided BO~\cite{liu2026chipletbo}.

\textbf{Task information.}
On Timeloop AlexNet with forest BO, reducing the task text to the objective and the parameter names lowers quality by \res{eval/tasktext/timeloop/min_vs_full/abs} ($p=$~\res{eval/tasktext/timeloop/min_vs_full/p}). \sys then still exceeds BO by \res{eval/tasktext/timeloop/min_vs_base/abs} ($p=$~\res{eval/tasktext/timeloop/min_vs_base/p}).
On the pools, removing our hints changes quality by \res{rev/h/hint/d} (CI \res{rev/h/hint/ci}) with Haiku on forest BO and by \res{rev/hint/d} (CI \res{rev/hint/ci}) in the default configuration. Neither change is significant, but the second interval does not exclude a loss of \res{rev/hint/lo_abs}.
Renaming all identifiers on three public pools (\res{eval/rename/tasks} tasks, \res{eval/rename/seeds/word} seeds) changes quality by \res{eval/rename/vs_ours/d} (CI \res{eval/rename/vs_ours/ci}), not detectably. Recognition of public source code is not ruled out.

In sum, \sys improves DSE on the live simulators and, on the pools, over the weaker of the two BO backbones.

\subsection{Q2: Does the Timing of an Intervention Matter?}
\label{sec:value}

Timing can matter only if the gain of an intervention differs across checkpoints in a way that is known when the controller decides.
A run cannot observe the paired gain $\Delta$ of Section~\ref{sec:motivation}, so we measure it with paired forks as there, but of fresh runs of the default configuration and for all three actions. The forks cover the \res{rev/q2/pool/tasks} tasks of the five pools not used for development and the eight Timeloop AlexNet tasks, with three seeds.
In each parent we fork the first decision after 16 evaluations and the first after 32, whatever the controller chose.
Branches take $A_0$, $A_1$, or $A_2$ and fill eight evaluations with BO, yielding the realized gains at \res{rev/q2/pool/states} pool and \res{rev/q2/live/states} live states. We compare them with the controller's scores at the fork (Eq.~\eqref{eq:gain} without the time weight).

On the pools, the score does not rank the realized gains of single windows: the rank correlation is \res{rev/q2/pool/rho} (CI \res{rev/q2/pool/rho_ci}, tasks resampled), and a positive score separates positive from non-positive gains with an area under the ROC curve (AUC) of \res{rev/q2/pool/auc} (CI \res{rev/q2/pool/auc_ci}).
The controller's choice realizes a mean gain of \res{rev/q2/pool/chosen}, no more than always taking $A_1$ or $A_2$ or a random choice.
On Timeloop, where \res{rev/q2/live/solved} of the \res{rev/q2/live/states} states had already met the target, the correlation is \res{rev/q2/live/rho} (CI \res{rev/q2/live/rho_ci}) and the AUC \res{rev/q2/live/auc} (CI \res{rev/q2/live/auc_ci}): there, the sign of the score is weakly informative.
The controller's choice realizes \res{rev/q2/live/chosen}, level with always taking $A_2$ (\res{rev/q2/live/always_a2}) and, not significantly, above always taking $A_1$ (\res{rev/q2/live/always_a1}) or a random choice (\res{rev/q2/live/random}, $p_{\mathrm{H}}=$~\res{rev/q2/live/vs_a1/p_holm}).
The timing of a single intervention thus offers little to exploit. \sys adapts the kind and amount of LLM help, as Q3 shows.

\begin{figure}[t]
  \centering
  \includegraphics[width=\columnwidth]{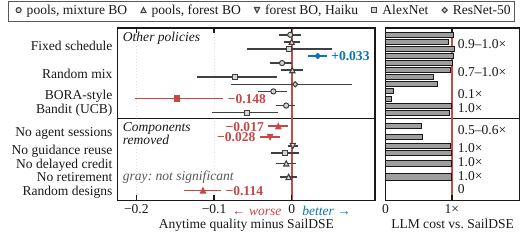}
  \caption{Policies and removed components minus \sys: anytime quality with 95\,\% CIs (left) and relative LLM cost of each setting (right).
  Red/blue: significantly worse/better than \sys ($p$ or $p_{\mathrm{H}}<0.05$ as reported in the text, pool reuse with Haiku: $p=$~\res{eval/abl/noguid/haiku/p}).}
  \label{fig:decisions}
\end{figure}

\subsection{Q3: How Much LLM Help Is Enough?}
\label{sec:allocation}

All policies share the LLM, prompts, resolver, guidance reuse, and eligibility checks (Fig.~\ref{fig:decisions}: policy minus \sys).

\begin{figure}[t]
  \centering
  \includegraphics[width=\columnwidth]{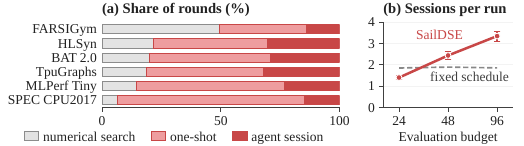}
  \caption{\sys's allocation on the pool suite: (a)~rounds by action (mixture BO), (b)~agent sessions per run, 95\,\% CIs (forest BO, dashed: fixed schedule).}
  \label{fig:allocation}
\end{figure}

\textbf{Kind and amount.}
On the pool suite with forest BO, removing agent sessions lowers anytime quality by \res{eval/abl/noagent/deepseek/abs} with DeepSeek ($p=$~\res{eval/abl/noagent/deepseek/p}) and by \res{eval/abl/noagent/haiku/abs} with Haiku ($p=$~\res{eval/abl/noagent/haiku/p}). An agent session at every checkpoint changes quality by \res{eval/policy/haiku/always_agent/d} (CI \res{eval/policy/haiku/always_agent/ci}, Haiku) at \res{eval/policy/haiku/always_agent/cost}$\times$ the LLM cost: on the pools, a few sessions are needed, and more buy nothing.
\sys sets their number from the run (Fig.~\ref{fig:allocation}): \res{rev/q3/sessions/b24} per run at 24 evaluations and \res{rev/q3/sessions/b96} at 96, with \res{rev/q3/a0_share/lo}--\res{rev/q3/a0_share/hi}\,\% of rounds left to numerical search across the pools.
The BORA-style controller keeps BORA's uncertainty and plateau triggers and its trust-adapted window, with its two LLM actions mapped to one-shot guidance calls. It rarely calls the LLM (\res{rev/q3/mix/bora/cost}$\times$ and \res{rev/q3/alexnet/bora/cost}$\times$ the cost), differs by \res{rev/q3/mix/bora/d} ($p_{\mathrm{H}}=$~\res{rev/q3/mix/bora/p_holm}) on the pool suite, and scores \res{rev/q3/alexnet/bora/abs} lower ($p_{\mathrm{H}}=$~\res{rev/q3/alexnet/bora/p_holm}) on AlexNet.

\textbf{Score and budgets.}
Budgets decide alongside the score: in the \res{rev/rules/pool/decisions} rounds of \res{rev/rules/pool/runs} pool runs, a positive score selects the action in \res{rev/rules/pool/positive_pct}\,\% and the default rule~(iv) in \res{rev/rules/pool/default_pct}\,\% (\res{rev/rules/pool/omega_only_pct}\,\% only through the time weight).

\textbf{Schedules distilled from the controller.}
A fixed schedule runs agent sessions at the first checkpoint and at the one nearest the midpoint of the search (evaluations 8 and \res{rev/q3/sched/second/b48}) and one-shot guidance at the others. A random mix draws each action with the controller's own action shares.
Both derive from the controller: two sessions is its rounded mean per run on the pool suite.
On the pool suite, the fixed schedule differs from \sys by \res{rev/q3/mix/sched/d} with mixture BO and fresh replies and by \res{eval/timing/two/d} with forest BO, and the random mix by \res{rev/q3/mix/rand/d} and \res{eval/timing/random/d}.
On live Timeloop, where the LLM budget blocks the fixed schedule's second session in \res{rev/q3/alexnet/sched/one_session_runs} and \res{rev/q3/r50/sched/one_session_runs} of \res{rev/q3/alexnet/sched/runs} runs, it differs by \res{rev/q3/alexnet/sched/d} (CI \res{rev/q3/alexnet/sched/ci}) on AlexNet and is ahead by \res{rev/q3/r50/sched/abs} (CI \res{rev/q3/r50/sched/ci}, $p_{\mathrm{H}}=$~\res{rev/q3/r50/sched/p_holm}) on ResNet-50. The random mix, at \res{rev/q3/alexnet/rand/cost}$\times$ and \res{rev/q3/r50/rand/cost}$\times$ the LLM cost, differs by \res{rev/q3/alexnet/rand/d} and \res{rev/q3/r50/rand/d}.
At budgets of 24 and 96 evaluations, the same rule (second session at evaluation \res{rev/q3/sched/second/b24} and \res{rev/q3/sched/second/b96}) differs by \res{rev/q3/b24/d} and \res{rev/q3/b96/d}.
No other schedule comparison is significant after adjustment ($p_{\mathrm{H}}\ge$~\res{rev/q3/schedules/p_holm_min}). On the pools, the intervals exclude differences beyond \res{rev/q3/schedules/pool_bound}, about the size of the framework's gain there.
A discounted upper-confidence-bound bandit~\cite{garivier2011upper} on the excess progress of Eq.~\eqref{eq:rate}, at equal cost, differs by \res{rev/q3/mix/bandit/d} on the pools and by \res{rev/q3/alexnet/bandit/d} on AlexNet, neither significantly ($p_{\mathrm{H}}\ge$~\res{rev/q3/bandit/p_holm_min}).
Post hoc, \sys makes \res{rev/q3/mix/calls/fewer_pct}\,\% fewer LLM calls per pool run than the schedule (\res{rev/q3/mix/calls/ours} vs.\ \res{rev/q3/mix/calls/sched}, $p=$~\res{rev/q3/mix/calls/p}) at the same quality.
Adaptation thus supplies the amount of LLM help. \sys sets it from the budget and the benchmark. The simple rules we tested without it are worse (no agent sessions, or BORA-style triggers on AlexNet) or costlier (a session at every checkpoint). Its distilled schedule keeps its quality but makes more LLM calls. A two-session rule chosen without \sys was not tested.

\subsection{Q4: What Carries the Gain?}
\label{sec:guidance-eval}

Reused guidance improves the validity of later BO proposals on live AlexNet: without it, the valid fraction falls from \res{eval/e9/valid/full_pct}\,\% to \res{eval/e9/valid/noguid_pct}\,\% ($p=$~\res{eval/e9/valid/p}), while the change in anytime quality, \res{eval/e9/noguid/d} (CI \res{eval/e9/noguid/ci}), is not detectable.
Removing delayed credit (active in \res{rev/q4/credit_runs} of \res{rev/q4/runs} runs) changes quality by \res{rev/q4/nocredit/d}, and removing advice retirement (active in \res{rev/q4/rollback_runs}) by \res{rev/q4/noretire/d}. Neither change is detectable.
Random designs in every slot of the fixed schedule, in effect random search, score \res{rev/q4/placebo/abs} lower than \sys on the pool suite with forest BO and fresh replies ($p_{\mathrm{H}}=$~\res{rev/q4/placebo/p_holm}, \res{rev/q4/placebo/seeds/word} seeds): LLM-guided search beats random search.

\begin{figure}[t]
  \centering
  \includegraphics[width=\columnwidth]{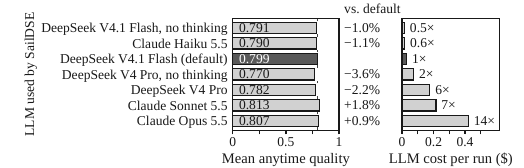}
  \caption{\sys with \res{eval/llm/n_settings/word} LLM settings: means over the same \res{eval/llm/opus/pairs} runs (\res{eval/llm/tasks} pool tasks, forest BO). No tests. Dashes: the default's quality.}
  \label{fig:models}
\end{figure}

\subsection{Generality and Scope}
\label{sec:eval-base}
\label{sec:limitations}

With Claude Haiku, \sys raises mean anytime quality for all \res{eval/base/fw/n/word} backbones that we tested on \res{eval/base/fw/tasks} pool tasks with \res{eval/base/fw/seeds/word} seeds, significantly for the \res{eval/base/fw/n_non_bo/word} non-BO ones ($p\le$~\res{eval/base/fw/gain_p_max}). The two BO backbones rank highest alone and within \sys. On live ResNet-50, \sys with Haiku gains \res{eval/e4/sys/gain} over BO ($p=$~\res{eval/e4/sys/p}).
Across \res{eval/llm/n_settings/word} LLM settings, mean anytime quality stays within \res{eval/llm/q_lo}--\res{eval/llm/q_hi} while the LLM cost per run varies \res{eval/llm/cost_range}-fold (Fig.~\ref{fig:models}).
The scope has three limits. Six domains, including HLS, are evaluated on pools, which bound the reachable designs and exclude tools in the loop. Every task has a single objective. Part of the gain depends on the task text and hints in our prompts.
We will release the code, prompts, and decision traces.

\section{Conclusion}
\label{sec:conclusion}

\sys intervenes selectively and adaptively: it chooses the kind and amount of LLM help from the search's progress and budgets, and we judge it by its gain over numerical search at equal budget.
On three live Timeloop workloads, it improves anytime quality over BO by \res{rev/tl/rel_lo}--\res{rev/tl/rel_hi}\,\%. Against AgentDSE, it spends \res{eval/agentdse/all/ours_m/cost_saving_pct}\,\% less on LLM calls with no detectable difference in quality.
On pre-evaluated pools, the gain is significant only over the weaker of two BO backbones.
There, a few bounded agent sessions are needed and suffice (on live Timeloop, the LLM budget set their number), and the amount the controller finds can be frozen into a fixed schedule with no detectable loss of quality.
The same criterion can be applied to other LLM-assisted searches.

\ifincludedisclosure
\section*{Content Generated by AI}
The authors used generative AI tools (Claude and ChatGPT) to assist with developing plotting scripts and editing the text for grammar and clarity. 
The LLMs evaluated in Sec.~\ref{sec:setup} and Fig.~\ref{fig:models} generated design proposals
and search guidance (Sec.~\ref{sec:execution}) as part of the experiments.
All research ideas, design decisions, experiments, and results are the authors’ own, and the authors reviewed and take responsibility for all content.
\fi

\clearpage
\bibliographystyle{IEEEtran}
\bibliography{refs}
\end{document}